\documentclass[submission,copyright,creativecommons]{eptcs}
\providecommand{\event}{ACL2 2026} 
\usepackage{breakurl}              
\usepackage{underscore}           

\usepackage{graphicx}
\usepackage{xcolor} 
\usepackage{amsmath}
\usepackage{amsthm}
\usepackage{amsfonts}
\usepackage{amssymb}

\usepackage{listings}
\definecolor{commentsColor}{rgb}{0.497495, 0.497587, 0.497464}
\definecolor{keywordsColor}{rgb}{0.000000, 0.000000, 0.635294} 
\definecolor{stringColor}{rgb}{0.558215, 0.000000, 0.135316}
\title{A Mechanical Proof of Stirling's Approximation in ACL2(r)}
\author{Ruben Gamboa
\institute{University of Wyoming  \\ Laramie, Wyoming \\ \& Kestrel Institute \\ Palo Alto, California}
\email{ruben@uwyo.edu}
}
\def\titlerunning{Stirling's Approximation}
\def\authorrunning{Gamboa}
\begin{document}
\maketitle

\begin{abstract}
Stirling's approximation to the factorial function is used extensively in science, 
appearing, for example, in thermal physics, where it is used to calculate entropy.
It is also relevant to computer science, 
where it can be used to estimate the log of the factorial function, resulting in 
the familiar $O(n \ln n)$ bound for sorting. This paper describes a 
formalization in ACL2(r) of Stirling's approximation to the factorial function 
and its logarithm. Following the original mathematical 
derivation, the proofs proceed by first showing that Stirling's formula is 
correct up to a constant factor, then showing what the value of the constant 
must be. Along the way, an important equation due to Wallis is needed. This 
equation is especially significant to the ACL2 community, since its proof relies 
heavily on induction. The proof of Stirling's theorem and Wallis's formula also 
rely on the calculation of many integrals and the principle of integration by 
parts. As such, this formal proof serves both to validate ACL2(r)'s theory of 
integration, and to suggest some possible improvements.
\end{abstract}

\section{Introduction}
\label{sec:intro}

In this paper, we present a formal proof of Stirling's approximation to the 
factorial function in ACL2(r). This important approximation is used extensively
in science, for example in thermal physics. It is also used in computer science,
where it can be used to estimate the log of the factorial function, which appears
naturally in the analysis of sorting algorithms and results in the familiar
$O(n \ln n)$ lower bound for sorting. 

Stirling's approximation is usually written in
one of two forms:
\begin{itemize}
\item $n! \sim \sqrt{2 \pi n} \left(\frac{n}{e}\right)^n$, or
\item $\ln(n!) \sim n \ln n - n + \ln(\sqrt{2\pi n})$.
\end{itemize}
The symbol $\sim$ is used here formally to indicate asymptotic equivalence. In
particular, $f(n) \sim g(n)$ means that $\lim_{n \to \infty} f(n)/g(n) = 1$.
ACL2(r) uses non-standard analysis, which provides rigorous definitions of
infinitesimal and infinite quantities. In non-standard analysis, for example,
we can say that $x \approx y$ when $|x-y|$ is infinitesimal. Note that the
notions of $\approx$ and $\sim$ are similar but different. For instance,
$f(n) \sim g(n)$ does not imply that $f(n) \approx g(n)$. Think, for example,
of $f(n) = n$ and $g(n) = n + 1$. Unfortunately, both notions are informally
translated as ``approximately equal'' in English, which can lead to confusion.
In fact, some published proofs have (fixable) flaws that arise from this 
confusion.

We note that Stirling's approximation presents us with a seeming paradox.
The left-hand side of the approximation is the familiar factorial function,
which is trivial to define in ACL2. In fact, it's the first recursive function
that many users learn to define in any language, including ACL2. The right-hand
side, on the other hand, features the transcendental numbers $e$ and $\pi$, and
the irrational function $\sqrt{\cdot}$, which are not in the language of ACL2.
We also note that this result is Problem \#90 in Freek Wiedijk's list 
``Formalizing 100 Theorems''~\cite{freek:100-thms}.

Most proofs of Stirling's approximation follow a similar approach, e.g.,~\cite{Mercer2023}.
The proof starts by taking the log of the factorial function:
$\ln(n!) = \sum_{k=1}^{n} \ln(k),$ conveniently replacing the product with a sum.
The sum is then approximated by replacing it with an integral, so that
$\ln(n!) \approx \int_1^n \ln(x) \, dx.$
(Note that the use of $\approx$ here is informal.)
The integral can be evaluated by parts, resulting in
$\ln(n!) \approx n \ln n - n + 1.$
This is formalized in Sec.~\ref{sec:stage}.

This is followed in Sec.~\ref{sec:error} by a careful analysis of the summation
$\sum_{k=1}^{n} \ln(k)$. This summation is almost equal to the trapezoidal approximation
to the integral $\int_1^n \ln(x) \, dx$, missing only a factor of $1/2 \ln(n)$.
So we have that
$$\ln(n!) - \frac{1}{2} \ln(n) = n \ln n - n + 1 + E(n),$$
where $E(n)$ is the error term of the trapezoidal approximation.
Crucially, $E(n)$ is bounded and increasing, so it converges to some constant,
say $K$.
Evaluating the exponential of both sides of this equation, we have that
$$n! \approx C\cdot\left(\frac{n}{e}\right)^n \sqrt{n},$$
where $C = e^{K+1}$ is some constant. This is formalized in 
Sec.~\ref{sec:error}.

In Sec.~\ref{sec:wallis} we formalize Wallis's product formula for $\pi$, which 
was known to Stirling. This formula can then be used to show that the constant 
$C$ is in fact $\sqrt{2 \pi}$, which results in the final form of Stirling's 
approximation. This is formalized in Sec.~\ref{sec:putting-together}.

\section{Setting the Stage}
\label{sec:stage}

The factorial function is defined
in the ACL2 book \texttt{arithmetic/factorial.lisp} as follows:
\begin{lstlisting}
(defun factorial (n)
  (if (zp n)
      1
    (* n (factorial (1- n)))))
\end{lstlisting}
Many of the functions we will be using are more convenient to define with an index
$i$ that starts at 1 and goes up to $n$, so we introduce a corresponding
definition for factorial:
\begin{lstlisting}
(defun iter-factorial (i n)
  (declare (xargs :measure (nfix (- n i))))
  (if (zp (- n i))
      (if (zp n)
          1
          n)
      (* i (iter-factorial (1+ i) n))))
\end{lstlisting}
ACL2 proved that these two definitions are related by
\texttt{(factorial n) = (iter-factorial 1 n)}.

Next, we define the function \texttt{sum-ln} that computes the sum of the
logs from $i$ to $n$. That is,
$$\text{\texttt{(sum-ln i0 n)}} \triangleq \sum_{i=i_0}^{n} \ln(i).$$
As is well-known, $\ln(n!) = \sum_{i=1}^{n} \ln(i)$. In ACL2, this can be
shown as follows:
\begin{lstlisting}
(defthmd ln-factorial
    (implies (posp n)
             (equal (acl2-ln (factorial n))
                    (sum-ln 1 n))))
\end{lstlisting}
Aside: It was easier to prove this theorem for the function \texttt{iter-factorial}
first. Throughout the proof effort, we chose which definition to use in each case.

The sum $\sum_{i=1}^{n} \ln(i)$ is almost the trapezoidal approximation to the integral
$\int_1^n \ln(x) \, dx.$ The trapezoidal 
approximation is actually given by
$$T(1,n) = \frac{1}{2} \ln(1) + \sum_{i=2}^{n-1} \ln(i) + \frac{1}{2} \ln(n).$$
Since $\ln(1) = 0$, we have that $\sum_{i=1}^{n} \ln(i) = T(1,n) + \frac{1}{2} \ln(n)$, so the sum is
slightly larger.

The integral is easier to compute than the sum, as anyone who's taken calculus
knows. We could compute this integral in ACL2 using integration by parts, 
which we formalized as part of this project, since it's needed for the proof of 
Wallis's Product~\cite{Ga:wallis-theorem}. But
it is simpler to use the Fundamental Theorem of Calculus (FTC). The FTC was
formalized previously in ACL2(r)~\cite{Kau:ftc}.

To use the FTC, we define the function \texttt{ln-antiderivative} as
$x\ln(x) - x$. Then we show that the derivative of this function really
is $\ln(x)$. This is done using the previously formalized theory
of differentiation in ACL2(r)~\cite{Gam:dissertation, GaCo:chain-rule, DBLP:conf/itp/ReidG11}. 
Finally, we can invoke the FTC, though this is somewhat tedious, since
it requires the definition of several temporary functions (e.g., the
partition of the interval, the values of the function at the points in
the partition, the associated Riemann sum, and the integral itself).
The final result is the following theorem:
\begin{lstlisting}
(defthmd int-ln-computation
  (implies (and (inside-interval-p a (positive-domain))
                (inside-interval-p b (positive-domain)))
            (equal (int-ln a b)
                   (+ (- (* b (acl2-ln b))
                         (* a (acl2-ln a)))
                      (- a b)))))
\end{lstlisting}
In the special case where $a=1$, this reduces to
\begin{lstlisting}
(defthmd int-ln-from-1-computation
  (implies (and (realp b)
                (<= 1 b))
           (equal (int-ln 1 b)
                  (+ (* b (acl2-ln b))
                     (- b)
                     1))))
\end{lstlisting}
And in the important special case that $a=i$ and $b=i+1$, we have
\begin{lstlisting}
(defthmd int-ln-integer-interval
  (implies (and (integerp i)
                (<= 1 i))
           (equal (int-ln i (1+ i))
                  (+ (* (1+ i) (acl2-ln (1+ i)))
                     (- (* i (acl2-ln i)))
                     -1))))
\end{lstlisting}

\section{Estimating the Error Term}
\label{sec:error}

We now turn to the
error in a single trapezoid of the approximation, then we can add all the errors due to the
$n-1$ trapezoids from 1 to $n$.
We proceed as follows, though we note that the general plan is not
actually formalized in ACL2(r). Rather, we describe now how we 
discovered the proof that we actually formalized. This derivation 
is based on a similar derivation in~\cite{Trap:rule}.

Let $f(x)$ be a smooth function in the range $[i,i+1]$. For simplicity, we tacitly
assume that $f(x)$ is never negative. Its integral can be computed by parts as
$$\int_i^{i+1} f(x) \, dx = \left[(x+A)f(x)\right]_i^{i+1} - \int_i^{i+1} (x+A)f'(x) \, dx$$
where we are free to choose the constant $A$ as we wish. We choose $A$ to make the first 
term equal to the trapezoidal approximation, which is given by
$T(i,i+1) = \frac{f(i) + f(i+1)}{2}.$
Solving for $A$, we get $A = -(i + 1/2)$, so that
$$\int_i^{i+1} f(x) \, dx = T(i, i+1) - \int_i^{i+1} (x-(i + 1/2))f'(x) \, dx$$
Evidently, the error in the trapezoidal approximation is given by the second
integral, so we focus on that. Again, we evaluate by using integration by
parts:
\begin{multline*}
\int_i^{i+1} (x-(i + 1/2))f'(x) \, dx = \\ \left[\left(\frac{1}{2}(x-(i + 1/2))^2+B\right)f'(x)\right]_i^{i+1} - \int_i^{i+1} \left(\frac{1}{2}(x-(i + 1/2))^2+B\right)f''(x) \, dx$$
\end{multline*}
Choosing $B=-1/8$ makes the first term vanish, so we have that
$$\int_i^{i+1} f(x) \, dx = T(i, i+1) + \int_i^{i+1} \left(\frac{1}{2}(x-(i + 1/2))^2-\frac{1}{8}\right)f''(x) \, dx$$
Then, if we choose a bound $M_{i}$ on $|f''(x)|$ in the range $[i,i+1]$, we have that
$$\int_i^{i+1} f(x) \, dx \le T(i, i+1) + M_{i}\cdot\int_i^{i+1} \left(\frac{1}{2}(x-(i + 1/2))^2-\frac{1}{8}\right) \, dx$$

It is important to realize that the derivation above does not need to
be formalized. Starting from the above inequality and computing the integrals
will naturally lead to the correct bounds on the error term, at the cost
of having the initial terms appear as if by magic (as if often the case in
math textbooks). Now that we've seen the derivation, we can proceed with the
actual formalization in ACL2(r), which proceeds in reverse order.

Start by defining the term under the error integral:
\begin{lstlisting}
(defun trapezoidal-error-integrand (i x)
  (let ((i (realfix i))
        (x (realposfix x)))
    (- (/ (expt (- x (+ i 1/2)) 2) 2) 1/8)))
\end{lstlisting}
The intent here is that $x$ is in the range $[i,i+1]$, so that the integral of 
this function over that range is the entire error term. This is not enforced
here, but appears as a hypothesis in some theorems that use this function. A
similar convention applies to other functions defined in this section.

Aside: You may notice the use of \texttt{let} to fix the input arguments to be
of the expected types. Inspired by~\cite{15-swords-fty}, we followed this
convention to manage the number of cases in subsequent proofs. Doing so simplified
the proof effort.

Next, we defined the antiderivative of this function and invoked the FTC to
compute the integral, which turns out to be $-1/12$:
\begin{lstlisting}
(defthmd int-trapezoidal-error-integrand-i-to-i+1
  (implies (and (integerp i)
                (< 0 i))
            (equal (int-trapezoidal-error-integrand i i (1+ i))
                   -1/12)))
\end{lstlisting}

What we really want, of course, is to reason about the error in the trapezoidal
approximation of $\ln(x)$, not some generic function with bounded second
derivative. So we define the actual error term as follows:
\begin{lstlisting}
(defun trapezoidal-error-integrand-for-ln (i x)
  (let ((i (realfix i))
        (x (realposfix x)))
    (* (trapezoidal-error-integrand i x)
       (- (/ (expt x 2))))))
\end{lstlisting}
Compare this with $\int_i^{i+1} \left(\frac{1}{2}(x-(i + 1/2))^2-\frac{1}{8}\right)f''(x) \, dx$,
where $f(x) = \ln(x)$ and $f''(x) = -1/x^2$.

Again, we proceed by defining the antiderivative of this function and invoking
the FTC to compute the integral. The highlights are as follows:
\begin{lstlisting}
(defun trapezoidal-error-integrand-for-ln-antiderivative (i x)
  (let ((i (realfix i))
        (x (realposfix x)))
    (* -1/2
       (+ x
          (- (* (+ (* 2 i) 1)
                (acl2-ln x)))
          (- (/ (* i (1+ i)) x ))))))

(defthmd int-trapezoidal-error-integrand-for-ln-computation
  (implies (and (inside-interval-p a (positive-domain))
                (inside-interval-p b (positive-domain))
                (realp i))
           (equal (int-trapezoidal-error-integrand-for-ln i a b)
                  (- (trapezoidal-error-integrand-for-ln-antiderivative 
                       i b)
                     (trapezoidal-error-integrand-for-ln-antiderivative 
                       i a)))))
\end{lstlisting}

Next, we proceed to connect this result to the trapezoidal approximation of 
$\ln(x)$. We do so by considering the right-hand side of the equation
$$\int_i^{i+1} f(x) \, dx = T(i, i+1) + \int_i^{i+1} \left(\frac{1}{2}(x-(i + 1/2))^2-\frac{1}{8}\right)f''(x) \, dx$$
Expanding the integral and simplifying yields the following result:
\begin{lstlisting}
(defthmd int-trapezoidal-error-integrand-for-ln-computationa-rhs
  (implies (and (realp i)
                (< 0 i))
           (equal (+ (int-trapezoidal-error-integrand-for-ln i i (1+ i))
                     (/ (+ (acl2-ln (1+ i)) (acl2-ln i)) 2))
                  (+ (* (1+ i) (acl2-ln (1+ i)))
                     (- (* i (acl2-ln i)))
                     -1))))
\end{lstlisting}
The term on the right is exactly equal to $\int_i^{i+1} \ln(x) \, dx$.
This would be an amazing coincidence, except that we know we picked the
constants $A$ and $B$ precisely to make this happen. Again, ACL2(r) does
not validate the steps in our derivation, but it does validate that the
choices we made were correct. That result is conveniently stated if we
introduce two new functions. Let \texttt{(ln-trapezoid-step i)} be the
area of the trapezoid from $i$ to $i+1$, and let 
\texttt{(ln-trapezoid-step-error i)} be the error given by
\texttt{int-trapezoidal-error-integrand-for-ln} on that range. Then we
have shown everything necessary to prove the following theorem:
\begin{lstlisting}
(defthmd int-ln-trapezoid-error-step
 (implies (and (realp i)
               (< 0 i))
          (equal (int-ln i (1+ i))
                 (+ (ln-trapezoid-step i)
                    (ln-trapezoid-step-error i)))))
\end{lstlisting}
In a sense this theorem does not introduce any new concepts, but by naming the
terms in the sum explicitly, it communicates the meaning of the equation while
hiding how the terms are computed. E.g., the error term is an integral in its
own right, but that detail is hidden for the rest of the proof.

We can now set bounds on the error term. Since 
\texttt{trapezoidal-error-integrand-for-ln} is defined as the product of two
non-positive numbers, it must be non-negative. Therefore, its integral (and thus
\texttt{ln-trapezoid-step-error}) must also be non-negative. We will soon show how
to get a tighter lower bound.

To find an upper bound, we notice that $\frac{1}{x^2}$ is a decreasing function
and always positive, so that $\frac{1}{x^2} \le \frac{1}{i^2}$ for $x$ in the 
range $[i,i+1]$. So the term $\frac{1}{x^2}$ can be removed from the integral
and replaced with the constant $\frac{1}{i^2}$, which can be pulled out of the
integral.
\begin{lstlisting}
(defthm-std int-trapezoidal-error-integrand-for-kln-upper-bound-lemma
  (implies (and (realp i)
                (< 0 i))
           (<= (int-trapezoidal-error-integrand-for-ln i i (1+ i))
               (* (expt i -2)
                  -1 (int-trapezoidal-error-integrand i i (1+ i)))))
\end{lstlisting}
Earlier we showed that the integral in the right-hand side is equal to $-1/12$,
which results in the following upper bound for the error term:
\begin{lstlisting}
(defthm int-trapezoidal-error-integrand-for-ln-upper-bound
  (implies (posp i)
            (<= (int-trapezoidal-error-integrand-for-ln i i (1+ i))
                (* 1/12 (expt i -2)))))
\end{lstlisting}
Similarly, we can obtain a tighter lower bound for the error term by
observing that $\frac{1}{x^2} \ge \frac{1}{(i+1)^2}$. That gives
\begin{lstlisting}
(defthm int-trapezoidal-error-integrand-for-ln-lower-bound
  (implies (posp i)
           (<= (* 1/12 (expt (1+ i) -2))
               (int-trapezoidal-error-integrand-for-ln i i (1+ i)))))
\end{lstlisting}

That settles the error term for a single trapezoid. It is now possible to 
extend this to the sum of all the trapezoids from 1 to $n$. For example,
here is the value of the sums of the integral of $\ln(n)$ from 1 to $n$:
\begin{lstlisting}
(defun sum-int-ln (i n)
  (declare (xargs :measure (nfix (- n i))))
  (if (zp (- n i))
      0
      (+ (int-ln i (1+ i))
         (sum-int-ln (1+ i) n))))
\end{lstlisting}
Entirely analogous functions are defined to extend the trapezoidal approximation
and its error: 
\begin{itemize}
\item \texttt{(ln-trapezoid-approximation i n)}
\item \texttt{(ln-trapezoid-approximation-error i n)}
\end{itemize}
A simple induction suffices to show that these three sums are related:
\begin{lstlisting}
(defthmd int-ln-trapezoid-approximation-lemma
  (implies (and (posp i)
                (posp n))
          (equal (sum-int-ln i n)
                  (+ (ln-trapezoid-approximation i n)
                     (ln-trapezoid-approximation-error i n))))
  :hints ...)
\end{lstlisting}
Now we can explore more closely each of the three sums in the equation.

The term \texttt{(sum-int-ln i n)} can be easily simplified. It is a telescoping
series, so its value can be computed quickly with induction. But since the theory of
integration in ACL2(r) includes the theorem that 
$\int_a^b f(x)\,dx = \int_a^c f(x)\,dx + \int_c^b f(x)\,dx$
we chose to extend that result to include an arbitrary set of adjacent intervals.
Then using that result, we easily get that
$$\texttt{(sum-int-ln i n)} = \sum_1^n \int_i^{i+1} \ln(x)\,dx = \int_1^n \ln(x)\,dx = n \ln(n) - n + 1$$

As for \texttt{(ln-trapezoid-approximation i n)}, this is 
$\sum_{i=1}^n \frac{1}{2} (\ln(i) + \ln(i+1))$. Using induction, ACL2(r)
proves that 
$$\sum_{i=1}^n \frac{1}{2} (\ln(i) + \ln(i+1)) = \frac{1}{2} \ln(1) + \sum_{i=2}^{n-1} \ln(i) + \frac{1}{2} \ln(n)$$
Better yet, since $\ln(1) = 0$, this simplifies to
$$\sum_{i=1}^n \frac{1}{2} (\ln(i) + \ln(i+1)) = \sum_{i=1}^{n} \ln(i) - \frac{1}{2} \ln(n)$$
The sum of the logs is just $\ln(n!)$, so we have established this important
lemma in ACL2(r):
\begin{lstlisting}
(defthm ln-factorial-as-stirling-term-lemma-2
  (implies (and (integerp n)
                (< 1 n))
          (equal (acl2-ln (factorial n))
                 (+ (* n (acl2-ln n))
                    (- n)
                    1
                    (* 1/2 (acl2-ln n))
                    (- (ln-trapezoid-approximation-error 1 n)))))
  :hints ...)
\end{lstlisting}
To bring out the form of Stirling's approximation more directly, we rewrite
this theorem as follows:
\begin{lstlisting}
(defthm ln-factorial-as-stirling-term-lemma
  (implies (and (integerp n)
                (< 1 n))
           (equal (acl2-ln (factorial n))
                  (+ (acl2-ln (expt n n))
                     (- n)
                     (acl2-ln (acl2-sqrt n))
                     (- 1 (ln-trapezoid-approximation-error 1 n)))))
  :hints ...)
\end{lstlisting}
Evaluating the exponential of both sides of this equation shows Stirling's 
approximation taking shape:
\begin{lstlisting}
(defthm factorial-as-stirling-term-lemma-2
  (implies (and (integerp n)
                (< 1 n))
           (equal (factorial n)
                  (* (expt n n)
                     (/ (acl2-exp n))
                     (acl2-sqrt n)
                     (acl2-exp 
                      (- 1 (ln-trapezoid-approximation-error 1 n))))))
  :hints ...)
\end{lstlisting}
The first three terms on the right-hand side are exactly as found in
Stirling's approximation, so we combine them in the same way that they appear
there: 
\begin{lstlisting}
(defthm factorial-as-stirling-term-lemma
  (implies (and (integerp n)
                (< 1 n))
           (equal (/ (factorial n)
                     (* (expt n n)
                        (/ (acl2-exp n))
                        (acl2-sqrt n)))
                  (acl2-exp 
                   (- 1 (ln-trapezoid-approximation-error 1 n)))))
  :hints ...)
\end{lstlisting}
We see now that the remaining term in the right-hand side must be the
``constant'' that Stirling found to be $\sqrt{2\pi}$. The fact that this
``constant'' is a function of $n$ requires care
to address properly.

Recall that \texttt{(ln-trapezoid-approximation-error 1 n)} is the sum of the error
terms in the trapezoid approximation. We found tight error bounds for the
approximation of a single trapezoid, and these extend by induction to
the entire sum. So we have that
$$\sum_{i=1}^{n-1} \frac{1}{12} \frac{1}{(i+1)^2}
\le E(1,n)
\le \sum_{i-1}^{n-1} \frac{1}{12} \frac{1}{i^2}
$$
where $E(1,n)$ is the error in the trapezoid approximation.
The upper and lower bounds can be simplified by removing the
constant terms out of the sums, giving
$$ \frac{1}{12} \sum_{i=1}^{n-1}\frac{1}{(i+1)^2}
\le E(1,n)
\le \frac{1}{12} \sum_{i=1}^{n-1} \frac{1}{i^2}
$$
The remaining sum is of the form $\sum_{i=1}^{n} \frac{1}{i^2}$, which
is the famous Basel series. We define in ACL2(r) the function
\texttt{(basel-series i n)} such that
$$\texttt{(basel-series i0 n)} = \sum_{i=i_0}^{n-1} \frac{1}{i^2}.$$
In a companion paper, we report on a 
formalization in ACL2(r) that this sum converges to $\pi^2/6$~\cite{Gam:basel}.
The Basel series is explored in that paper, and we will use two facts that are
established there. First, the Basel series and all its partial sums are
between 0 and 2. Second, when $m$ and $n$ are (infinitely) large integers,
\texttt{(basel-series 1 m)} and \texttt{(basel-series 1 n)} are (infinitesimally) close 
to each other, so the tail of the partial sum
\texttt{(basel-series m n)} is (infinitesimally) small.

These facts about the Basel series are easily translated into corresponding
facts about the total error from the trapezoidal approximation:
\begin{lstlisting}
(defthmd ln-trapezoid-approximation-error-gross-bounds
  (implies (and (posp m)
                (posp n)
                (<= m n))
           (and (<= 0
                    (ln-trapezoid-approximation-error m n))
                (<= (ln-trapezoid-approximation-error m n)
                    1/6))))

(defthmd ln-trapezoid-approximation-error-small-for-large-values
  (implies (and (posp m)
                (posp n)
                (<= m n)
                (i-large m)
                (i-large n))
          (i-small (ln-trapezoid-approximation-error m n))))
\end{lstlisting}
In Sec.~\ref{sec:putting-together}, we will show how these facts lead to
Stirling's approximation. But to get there, we need a lemma that will help
to compute the limit of the error term. So first we will prove in ACL2(r)
the Wallis product formula for $\pi$.

\section{The Wallis Product}
\label{sec:wallis}

Note: Parts of this section were presented in a Rump Session at the 
ACL2 Workshop 2025~\cite{Ga:wallis-theorem}.

The Wallis product formula for $\pi$ is given by
$$
\prod_{n=1}^{\infty} \frac{2n}{2n-1} \frac{2n}{2n+1}
= \frac{2}{1} \cdot \frac{2}{3} \cdot \frac{4}{3} \cdot \frac{4}{5} \cdot \frac{6}{5} \cdot \frac{6}{7} \cdots
= \frac{\pi}{2} $$
This formula can be proved by constructing a sequence of real numbers $W_n$ with the
following properties:
\begin{itemize}
\item $W_0 = \pi$
\item $W_1 = 2$
\item $W_n = \frac{n-1}{n} \cdot W_{n-2}$
\item $W_{n+1} \le W_n$
\end{itemize}
It is not at all obvious that such a sequence exists! The first three properties
seem to define a plausible sequence starting with $\pi, 2, \dots$, but there's
no obvious reason why the sequence should be decreasing.

It turns out, however, that letting $W_n = \int_0^{\pi} \sin^n(x) \, dx$ 
satisfies all the required properties, as we will now show. 
In ACL2(r), the sine and cosine functions were introduced in~\cite{Gam:dissertation}
and their derivatives in~\cite{DBLP:conf/itp/ReidG11}. We proceed by defining
$\sin^n(x)$ and its derivative as follows;
\begin{lstlisting}
(defun expt-sine (x n)
  (if (zp n)
      1
      (if (realp x)
          (expt (acl2-sine x) n)
          0)))

(defun expt-sine-prime (x n)
  (if (zp n)
      0
      (if (realp x)
          (* n (expt-sine x (1- n)) (acl2-cosine x))
          0)))
\end{lstlisting}
Using the Chain Rule, the fact that \texttt{expt-sine-prime} really is 
the derivative of \texttt{expt-sine} was then proved in ACL2(r).

We now compute the integral $\int_0^{\pi} \sin^n(x) \, dx$. But this time we
will not use the FTC, because that would require a closed-form solution for the
antiderivative. Instead, we use integration by parts to find a recurrence
relation for the integral.

The theory of integration by parts had not been proved in ACL2(r) previously,
but the Chain Rule was developed in~\cite{GaCo:chain-rule}. So we proved the
technique of integration by
parts in the usual way, that is by taking the integrals of the 
Chain Rule.
\begin{lstlisting}
(defthm integration-by-parts
  (implies (and (inside-interval-p a (bpfn-domain))
                (inside-interval-p b (bpfn-domain)))
           (equal (int-bpfn-u-plain*v-prime context a b)
                  (- (- (bpfn-u*v context b)
                        (bpfn-u*v context a))
                     (int-bpfn-u-prime*v-plain context a b)))))
\end{lstlisting}
Note that since ACL2 is first-order, the statement of this theorem is over
a definite integral, so it features the term $uv\vert_a^b - \int_a^b v\,du$ instead of 
the more familiar $uv - \int v\,du$.

Applying this theorem to $\sin^n(x)$ was done by defining
$u(x) = \sin^{n-1}(x)$ and $v'(x) = \sin(x)$. Then for $n\ge2$, 
the theorem gives
\begin{align*}
\int_0^\pi \sin^n(x)\, dx 
&= \int_0^\pi \sin^{n-1}(x)\, d(-\cos x) \\
&= -\sin^{n-1}(x) \cos(x) \vert_0^\pi + \int_0^\pi \cos(x)\, d(\sin^{n-1}(x)) \\
\intertext{Since $n-1>0$ and $\sin(0) = \sin(\pi) = 0$, that reduces to}
&= (n-1) \int_0^\pi \cos^2(x)\sin^{n-2}(x)\, dx \\
&= (n-1) \int_0^\pi (1-\sin^2(x))\sin^{n-2}(x)\, dx \\
&= (n-1) \int_0^\pi \sin^{n-2}(x)\, dx 
- (n-1) \int_0^\pi \sin^n(x)\, dx \\
\intertext{And moving the last term to the left-hand side gives}
n \int_0^\pi \sin^n(x)\, dx 
= (n-1) \int_0^\pi \sin^{n-2}(x)\, dx 
\end{align*}
That is exactly the recurrence relation we wanted,
as it shows $W_n = \frac{n-1}{n} W_{n-2}$.

Since $0 \le \sin(x) \le 1$ for $x\in[0,\pi]$, we have that 
$\sin^{n+1}(x) \le \sin^{n}(x)$, so that $\int_0^\pi \sin^{n+1}(x)\, dx \le \int_0^\pi \sin^{n}(x)\, dx$.
This argument was formalized in ACL2(r) to prove that
$W_{n+1} \le W_n$ as desired.

The remaining two properties of $W_n$ can be established by computing the
appropriate integrals. For $n=0$, we have
$W_0 = \int_0^\pi \sin^0(x)\, dx = \int_0^\pi \, dx = \pi.$
And for $n=1$, we have
$W_1 = \int_0^\pi \sin^1(x)\, dx = -\cos(\pi) + \cos(0) = 2.$

These results allow us to introduce the sequence $W_n$ as the constrained
function \texttt{(wallis n)}, using $W_n$ as the witness function.
From this point, we reason about $W_n$ without thinking about its
definition as an integral.

As mentioned previously, the first three properties of $W_n$ provide an 
inductive definition:
\begin{lstlisting}
(defun wallis-expansion (n)
  (if (zp n)
      (acl2-pi)
      (if (equal n 1)
          2
          (* (/ (- n 1) n)
             (wallis-expansion (- n 2))))))
\end{lstlisting}
ACL2(r) proves that this is just an alternative definition of 
\texttt{(wallis n)}.

It is convenient to focus on the recursive structure without directly
considering the base cases:
\begin{lstlisting}
 (defun wallis-factor (n)
  (if (and (integerp n)
           (<= 2 n))
      (* (/ (- n 1) n)
         (wallis-factor (- n 2)))
      1))
\end{lstlisting}
Recall that the sequence of $W_n$ can be thought of as two subsequences,
one for the odd indexes and one for the even indexes. By separating the 
recursive structure from the base cases, we can reason about both subsequences
at once, and lift the resulting theorems to all $W_n$ using the following
lemmas:
\begin{lstlisting}
(defthm wallis-expansion-for-evens
  (implies (and (natp n)
                (evenp n))
           (equal (wallis-expansion n)
                  (* (acl2-pi)
                     (wallis-factor n)))))

 (defthm wallis-expansion-for-odds
  (implies (and (natp n)
                (not (evenp n)))
           (equal (wallis-expansion n)
                  (* 2
                     (wallis-factor n)))))
\end{lstlisting}
Now that we know a formula for the odd and even terms of $W_n$, we can
derive a formula for the ratio of successive Wallis terms:
\begin{lstlisting}
(defthmd wallis-quotient-simplifier
  (implies (and (natp n)
                (not (evenp n))
                (<= 2 n))
           (equal (/ (wallis n) (wallis (1- n)))
                  (* (/ 2 (acl2-pi))
                     (/ (wallis-factor n)
                        (wallis-factor (1- n))))))
  :hints ...)
\end{lstlisting}
Focusing on the value on the left-hand side, it is reasonable to expect that
this ratio approaches 1 as $n$ gets large. To show that this is indeed the case,
consider the monotonicity property of the Wallis sequence. We have that
$W_{n+1} \le W_n \le W_{n-1}$.
Since $W_n$ is always positive, we can divide through by $W_{n+1}$ to get:
$$1 \le \frac{W_n}{W_{n+1}} \le \frac{W_{n-1}}{W_{n+1}}$$
But the indexes on the right term differ by 2, so we actually know that ratio
and thus find
$$1 \le \frac{W_n}{W_{n+1}} \le \frac{W_{n-1}}{W_{n+1}} = 1 + \frac{1}{n}$$
Since the standard part of the leftmost and rightmost terms are both 1, so is 
that of the middle term.
\begin{lstlisting}
(defthm wallis-quotient-asymptotic-2
  (implies (and (natp n)
                (i-large n))
           (equal (standard-part (/ (wallis n) (wallis (1- n)))) 
                  1)))
\end{lstlisting}
Combining the last two theorems, we find a very important lemma:
\begin{lstlisting}
(defthm wallis-product-lemma
  (implies (and (natp n)
                (not (evenp n))
                (i-large n))
           (equal (standard-part (/ (wallis-factor n) 
                                    (wallis-factor (1- n))))
                  (/ (acl2-pi) 2))))
\end{lstlisting}

We are almost done! What's left is to define the actual Wallis product formula
$\prod_{n=1}^{\infty} \frac{2n}{2n-1} \frac{2n}{2n+1}$:
\begin{lstlisting}
(defun wallis-product (n)
  (if (zp n)
      1
      (* (/ (* 2 n) (1- (* 2 n)))
         (/ (* 2 n) (1+ (* 2 n)))
         (wallis-product (1- n)))))
\end{lstlisting}
The important fact is that the Wallis product is precisely the ratio of successive
Wallis factors, which was shown in ACL2 using induction.
\begin{lstlisting}
(defthm wallis-product-lemma-1
  (implies (natp n)
           (equal (wallis-product n)
                  (/ (wallis-factor (1+ (* 2 n)))
                     (wallis-factor (* 2 n))))))
\end{lstlisting}
And that immediately results in
\begin{lstlisting}
(defthm wallis-product-convergence
  (implies (and (natp n)
                (i-large n))
           (equal (standard-part (wallis-product n))
                  (/ (acl2-pi) 2))))
\end{lstlisting}
The Wallis product is the way that $\pi$ appears in Stirling's approximation.

\section{Putting It All Together}
\label{sec:putting-together}

In this section, we combine the results of Sec.~\ref{sec:error} and Sec.~\ref{sec:wallis}
to finish the derivation of Stirling's approximation.
First, we introduce a function that computes the numerator in the Wallis product
formula:
\begin{lstlisting}
 (defun wallis-product-numerator (n)
   (if (zp n)
       1
       (* (expt (* 2 n) 2)
          (wallis-product-numerator (1- n))))))
\end{lstlisting}
Similarly, we introduce the denominator of the Wallis product formula. The
numerator and denominator are not of exactly the same size, but that is only
because of unnecessary multiplications by 1.
\begin{lstlisting}
(defun wallis-product-denominator-aux (n)
  (if (zp n)
      1
      (* (expt (1- (* 2 n)) 2)
         (wallis-product-denominator-aux (1- n)))))

(defun wallis-product-denominator (n)
  (* (wallis-product-denominator-aux n)
     (1+ (* 2 n))))
\end{lstlisting}
The important thing is that the Wallis product really is the ratio of these 
two functions. We show that in ACL2(r) as follows:
\begin{lstlisting}
(defthmd wallis-product-as-fraction
  (implies (natp n)
           (equal (wallis-product n)
                  (/ (wallis-product-numerator n)
                     (wallis-product-denominator n)))))
\end{lstlisting}

Now we consider the numerator and denominator in turn. Each factor in the
numerator looks like $4n^2$, so the numerator is just $4^n n!^2$. The 
denominator is a bit more complex. We need to define the double factorial
function, which is like the factorial function, but stepping down by 2 instead
of 1:
\begin{lstlisting}
(defun !! (n)
  (if (zp n)
      1
      (if (= n 1)
          1
          (* n (!! (- n 2))))))
\end{lstlisting}
Note that the double factorial can also be written in terms of factorials.
But what's really important for us is that the Wallis denominator can be
written conveniently in terms of the double factorial:
\begin{lstlisting}
(defthmd wallis-denominator-as-!!
  (implies (natp n)
           (equal (wallis-product-denominator n)
                  (* (!! (1- (* 2 n)))
                     (!! (1+ (* 2 n)))))))
\end{lstlisting}

Before proceeding any farther, we will restate the error term of the
trapezoidal approximation. The results of Sec.~\ref{sec:error} can be
written as
\begin{lstlisting}
(defthm ln-factorial-as-stirling-term
  (implies (and (integerp n)
                (< 1 n))
           (equal (acl2-ln (factorial n))
                  (+ (acl2-ln (expt n n))
                     (- n)
                     (acl2-ln (acl2-sqrt n))
                     (ln-stirling-constant-n n)))))
\end{lstlisting}
The term \texttt{(ln-stirling-constant-n n)} encapsulates the prior error
term. There is also a corresponding term \texttt{(stirling-constant-n n)}
that is the exponential of the first. Moreover, these sequences converge
to the constants \texttt{(ln-stirling-constant)} and \texttt{(stirling-constant)}, 
respectively---and yes, one is the exponential of the other. To complete the
derivation of Stirling's approximation, we just need to find the values of these
constants.

Now, we define functions corresponding that are scaled multiples of the
numerator and denominator. The scaling factor is chosen to bring in the 
error terms from the trapezoidal approximation:
\begin{lstlisting}
(defun scaled-wallis-numerator (n)
  (/ (* (expt 4 n) (expt (factorial n) 2))
     (expt (* (expt n n)
              (/ (acl2-exp n))
              (acl2-sqrt n))
           4)))

(defun scaled-wallis-denominator (n)
  (/ (* (!! (1- (* 2 n)))
        (!! (1+ (* 2 n))))
     (expt (* (expt n n)
              (/ (acl2-exp n))
              (acl2-sqrt n))
           4)))
\end{lstlisting}
These scaling factors cancel, so that the ratio of these two
functions is precisely the Wallis product.

The numerator term can be easily written with one
of the Stirling constants defined earlier.
\begin{lstlisting}
(defthmd scaled-wallis-numerator-as-stirling-constant
  (implies (and (natp n)
                (< 1 n))
           (equal (scaled-wallis-numerator n)
                  (* (expt 4 n)
                     (expt (stirling-constant-n n) 4)
                     (/ (expt (factorial n) 2))))))
\end{lstlisting}
Considerably more algebraic manipulation is required to find the corresponding
theorem for the denominator, but eventually ACL2(r) proves the following result:
\begin{lstlisting}
(defthmd scaled-wallis-denominator-as-stirling-constant
  (implies (and (integerp n)
                (< 1 n))
           (equal (scaled-wallis-denominator n)
                  (* (expt 4 n)
                     (expt (stirling-constant-n (* 2 n)) 2)
                     4
                     (1+ (* 2 n))
                     (/ (* 2 n))
                     (/ (expt (factorial n) 2))))))
\end{lstlisting}
Many semi-formal presentations of Stirling's approximation now take the ratio
of these two terms and \emph{cancel the constant terms}. But this is wrong,
because those are not actually constant terms---they are functions of $n$,
and the two instances have different values for $n$. We do know that for
large $m$ and $n$ the two ``constants'' are close, but that still has a
potential problem, since close terms can be cancelled across a product
only when all the terms in the product are limited. So all these facts need to be proved
before we can properly take this quotient, introduce the value of $\pi/2$ for
the Wallis product, and solve for Stirling's constant. The important step in
this sequence is the following lemma:
\begin{lstlisting}
(defthm lemma-17
  (implies (and (posp n)
                (i-large n))
           (equal (* (standard-part (expt (stirling-constant-n n) 4))
                     (standard-part (expt (stirling-constant-n (* 2 n)) 
                                          -2))
                     1/4)
                  (/ (acl2-pi) 2))))
\end{lstlisting}
The right-hand side comes from the Wallis product, and the left-hand side is
what's left when the scaled numerator and denominators are combined. From this
point, it is sufficient to observe that the two ``constants'' are actually
close when $n$ is large, so this can be rewritten as
\begin{lstlisting}
(defthmd stirling-constant-value
  (implies (and (posp n)
                (i-large n))
           (equal (stirling-constant)
                  (acl2-sqrt (* 2 (acl2-pi))))))
\end{lstlisting}
Earlier, we had proved Stirling's approximation but with the unknown constant
\texttt{stirling-constant}. We can now state that theorem fully, and this is
the major result of this paper:
\begin{lstlisting}
(defthm stirling-approximation-to-factorial
  (implies (and (natp n)
                (i-large n))
           (i-close (/ (factorial n)
                       (* (acl2-sqrt (* 2 (acl2-pi)))
                          (expt n n)
                          (/ (acl2-exp n))
                          (acl2-sqrt n)))
                    1)))
\end{lstlisting}
Since the natural log is continuous we can also state this result after taking
the log of both sides. This is typically written in the following version of
Stirling's approximation, and is the other major result of this paper:
\begin{lstlisting}
(defthm stirling-approximation-to-ln-factorial
  (implies (and (posp n)
                (i-large n))
           (i-close (acl2-ln (factorial n))
                    (+ (acl2-ln (expt n n))
                       (- n)
                       (acl2-ln (acl2-sqrt (* 2 (acl2-pi) n)))))))
\end{lstlisting}

\section{Conclusion}
\label{sec:conclusion}

In this paper, we presented a derivation of Stirling's approximation to the
factorial function. This beautiful theorem is quite mysterious, because it
connects a very simple recursive function over the natural numbers to
the transcendental numbers $\pi$ and $e$, and the square root function.
It is even more mysterious because the famous Basel series appears very
organically in the proof of the theorem.
And how often does one run into a $\sqrt{2\pi}$ term, anyway?

There are a few directions that we would like to explore in future work. First,
the results in Sec.~\ref{sec:error} are specific to the function $\ln(x)$, but the
argument can be carried out for any function that has a bounded second
derivative. This would give us a general theorem about the trapezoidal
approximation, even when the trapezoids are not all of unit width.

The second direction concerns the size of the error term in Stirling's 
approximation. The final statements of the theorem use the language of
asymptotic closeness, but in fact Stirling's approximation is surprisingly
good even for values of $n$ as small as 10. It would be interesting to explore 
the size of the error term in more detail.

The key step in Sec.~\ref{sec:error} estimated the sum of the logs
by an integral. Knowing the size of the error in the approximation was
critical, and that was computed by observing that the original sum was actually
close to the trapezoidal approximation. But the general problem of approximating
sums with integrals is very interesting and useful, and we would like to explore
this in the more general setting, leading to a proof of the Euler-Maclaurin 
formula for the error in ACL2(r).

Finally, this project required us to formalize several integrals in ACL2(r).
The theory of differentiation in ACL2(r) is reasonably strong. Simple 
derivatives can be formalized automatically~\cite{DBLP:conf/itp/ReidG11}. But
the situation for integration is disheartening. We had thought at one time
that the Fundamental Theorem of Calculus would be sufficient to formalize
most integrals, since the antiderivative could be introduced and proved correct
using the automatic differentiator. However, we found that it was very convenient
to have at least some other integration techniques available. If nothing else,
we plan to build a macro that is fed an antiderivative (which are hard to find
in general) and then automatically generates the boilerplate code necessary to
invoke the FTC.

\nocite{*}
\bibliographystyle{eptcs}
\bibliography{stirling}

\end{document}